\documentclass[reprint,aps, superscriptaddress,nofootinbib]{revtex4-1}

\usepackage{graphicx}
\usepackage{tikz}
\usepackage{dcolumn}% Align table columns on decimal point
\usepackage{bm}% bold math
\usepackage{color}
\usepackage{amsmath}
\usepackage{amssymb}
\usepackage{amsfonts}
\usepackage{amsthm}
\usepackage{subfig}
\usepackage{MnSymbol}
 \definecolor{ForestGreen}{rgb}{0.133, 0.545, 0.133}
 
\begin{document}

\title{Dynamics of Symmetry Breaking: Evolution of the Order Parameter in a Liquid Crystal}

\date{\today}

\author{John  Bowlan}

 \affiliation{%
Los Alamos National Laboratory, Los Alamos, New Mexico 87545, USA
}

\author{Oleg D. Lavrentovich}

 \affiliation{%
Advanced Materials and Liquid Crystal Institute, Department of Physics, Kent State University, Kent, 44242, USA
}

\author{Fumika Suzuki}
\email{fsuzuki@icepp.s.u-tokyo.ac.jp}
\affiliation{International Center for Elementary Particle Physics (ICEPP), The University of Tokyo, 7-3-1 Hongo, Bunkyo-ku, Tokyo
113-0033, Japan}

 \affiliation{%
Los Alamos National Laboratory, Los Alamos, New Mexico 87545, USA
}

\author{Wojciech H. Zurek}

 \affiliation{%
Los Alamos National Laboratory, Los Alamos, New Mexico 87545, USA
}

  \begin{abstract}
Evolution of the order parameter is central for the Kibble–Zurek mechanism (KZM): It is responsible for the scaling of defect density with quench rate, main KZM prediction. We study the evolution of the nematic director field during the Fr\'{e}edericksz transition in a liquid crystal. We show that it follows the analytical expression  for the dynamics of the order-parameter in the course of a second order phase transition recently obtained by Suzuki and Zurek [Proc. Natl. Acad. Sci. U.S.A. \textbf{122}, e2523903122 (2025)], providing a direct probe of the symmetry breaking process including attenuation, instantiation, and amplification ({\it aia}) of fluctuations responsible for the success of the adiabatic–impulse–adiabatic ({\it AIA}) scenario underlying KZM. Our results shed new light on the origin of the power-law scaling of topological defect density and elucidate the  symmetry-breaking dynamics at the foundation of KZM.
\end{abstract}

\maketitle

%\tableofcontents

The Kibble–Zurek mechanism (KZM) predicts the density of topological defects as well as other excitations created during a second-order phase transition. It combines the insight due to Kibble \cite{kzm1,kzm2} that emergence of topological defects is inevitable in the cosmological phase transitions with the realizations that defect density will be set by the universality class of the transition and the speed with which its critical region is traversed \cite{kzm3,kzm4,kzm5}. Its central prediction—the power-law scaling of defect density with the quench timescale—has been tested across a wide range of classical and quantum platforms  \cite{ kzm6,damski2005simplest,zoller,dziarmaga,polkovnikov2005universal,ruutu1996vortex,rysti2021suppressing,carmi,exp,   adolfo,coulomb,ulm2013observation,gardas,liu2020kibble,jacek, qc4,sinitsyn2024nonadiabatic,sadhasivam2024parametric,hindmarsh,bayocboc,moss2025universal, tyagi2025asymmetry,suzuki2025machine,grabarits2026fighting,suzuki2025competing,zhang2025kibble,dziarmaga2026monte,sinitsyn2026quasi,valizadeh2026symmetry, du2023kibble, clark2016universal, ko2019kibble, zhang2026quantum, bowick1994cosmological}. To date, experimental and numerical studies of the KZM have focused primarily on verifying this power-law scaling.
Here, we explore the foundations of the KZM by tracking the time evolution of the order parameter during a spontaneous symmetry-breaking phase transition in a liquid crystal. By probing the dynamics directly, our approach goes beyond conventional tests of defect-density scaling and provides direct access to the underlying physics of the Kibble–Zurek mechanism, as investigated in \cite{suzuki2025deconstructing}, and described below.\\

\begin{figure}[h]
\centering
\includegraphics[width=0.9\linewidth]{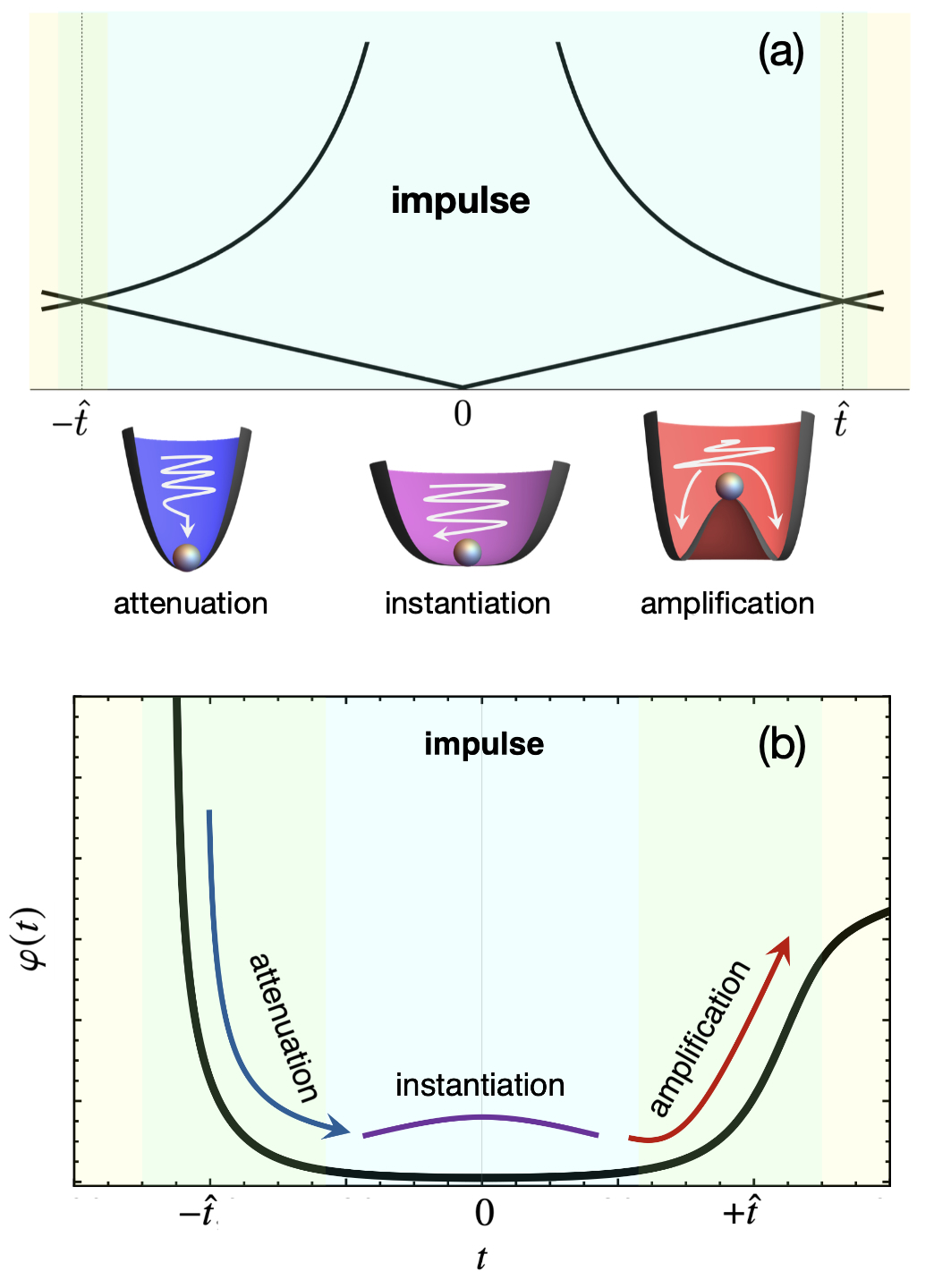}
\caption{(a) In the attenuation stage, fluctuations are suppressed as the system approaches the critical point. During instantiation, they are no longer attenuated. Their imprints on the order parameter deposited near the critical
point when the potential becomes flat persist, and then grow in the amplification stage, when they  seed domains of the new broken symmetry phase as the order parameter evolves toward
the new minima of the potential. (b) The analytical solution, Eq.~(\ref{sol}), directly describes the {\it aia} dynamics.
}
\label{fig1}
\end{figure}

\begin{figure*}[htbp]
\centering
{%
\includegraphics[clip,width=1.8\columnwidth]{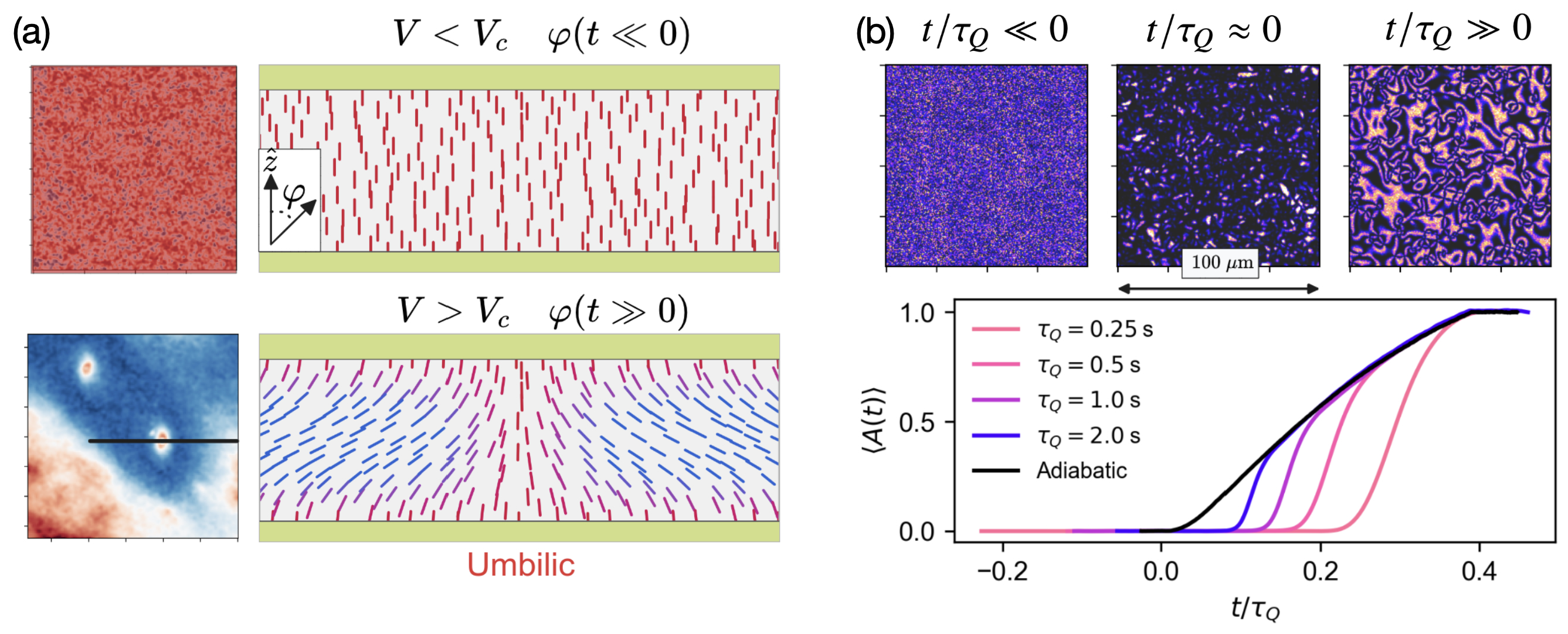} 
}
\caption{(a) Left: Defect texture observed with a high-speed polarized-light microscope during symmetry breaking. Top: $t<0,\quad V=0$: the nematic director is normal to the plane of the cell throughout the cell volume, and the sample  appears dark between crossed polarizers; the dark red pseudocolor indicates the low measured light intensity. Bottom: $t\gg0,\quad V>V_c$: the above-threshold electric field induces the director to realign toward the horizontal plane near the center of the cell. By fluctuations, different regions independently select different in-plane orientations of molecules, resulting in a dense texture of domains and defects. The black line shows a cross section through the core of an umbilic topological defect.  Right: Illustration of a cross section of the cell in the symmetric state (top) and the broken-symmetry state (bottom). Although the nematic director is nonpolar, its projection onto the cell's plane defines a two-dimensional vector field. The broken-symmetry state therefore spontaneously selects an in-plane orientation. (b) Top: The LC texture at different stages with $\tau_Q = 2$ s. The symmetric state at $V=0$ (left).  Frozen-in fluctuations near $V \approx V_c$ (center).  The broken-symmetry state at $V>V_c$ (right). Bottom: Example quench curves for fast quenches, showing the spatially averaged light intensity, $\langle A(t) \rangle$, averaged over the entire microscope field of view and normalized by the light intensity after the quench is complete and the domains have frozen in.} 
\label{fig2}
\end{figure*}

LC materials have long provided an important experimental platform for studying topological defect formation \cite{kleman2006topological, de1993physics, lavrentovich1998topological, volovik1983topological, klemencic2026tuneable} and for testing the KZM since the early development of the field \cite{chuang1991cosmology, yurke1992coarsening}. The so-called bend Fr\'{e}edericksz transition \cite{note:bend} of a nematic liquid crystal (LC)  considered here  is associated with the
spontaneous selection of an in-plane orientation by liquid crystal molecules.  It is therefore
natural to introduce the order parameter represented by a complex field, $ \Phi (\mathbf{x},t)=\Phi_x+i\Phi_y=\varphi (\mathbf{x},t)e^{i\psi(\mathbf{x},t)}$, where $\varphi$ denotes the magnitude of the molecular tilt and $\psi$
denotes its spontaneously selected orientation in the plane.  This system has been previously used to verify KZM scaling of post-transition defect density \cite{fowler2017kibble}. Building on this, the present work focuses  on the dynamics of the order parameter and directly probes the adiabatic–impulse–adiabatic ({\it AIA}) scenario underlying the KZM through the attenuation, instantiation, and amplification ({\it aia}) dynamics of symmetry breaking, which has so far eluded experimental confirmation. 

The simplest $O(2)$-symmetric Landau--Ginzburg (LG) potential is $V(\Phi)
    =\frac{1}{8}\left[|\Phi|^4-2\epsilon |\Phi|^2
    \right]$, which gives the Langevin equation \cite{lg,lg2,fumika, aguilera2022vortices,rottman2026topological}:
\begin{equation}\label{langevin}
    \ddot{\Phi}+\eta\dot{\Phi}-\nabla^2 \Phi+ \frac{1}{2}
    \left(|\Phi|^2-\epsilon\right)\Phi=\vartheta(\mathbf{x},t).
\end{equation}
Here $\eta$ denotes the damping constant,  $\vartheta $ represents the noise,  and the quench parameter $\epsilon$ varies in time as $\epsilon =t/\tau_Q$  where $\tau_Q$ is the quench timescale. The noise has two components and is taken to satisfy  $\left\langle \vartheta_i(\mathbf{x},t) \vartheta_j(\mathbf{x}',t') \right\rangle = 2\eta\theta\, \delta_{ij} \delta(\mathbf{x}-\mathbf{x}') \delta(t-t')$ with the temperature $\theta$.

To focus on the temporal dynamics of the order parameter we neglect spatial dependence and noise and consider a homogeneous order parameter, $\Phi(\mathbf{x},t)\rightarrow \Phi(t)$. In this limit, all spatial derivative terms vanish. In the overdamped limit \cite{aguilera2022vortices} the magnitude $\varphi(t)$ obeys;
\begin{eqnarray}\label{temporaleq}
 \eta \dot{\varphi}(t)+\frac12 (\varphi (t)^3-\epsilon (t) \varphi (t))=0,
\end{eqnarray}
that represents the dynamics of the magnitude $\varphi(t)=|\boldsymbol{\Phi}(t)|$ of the underlying $O(2)$ order parameter. As shown in Ref.~\cite{suzuki2025deconstructing}, the time evolution of the order parameter during a symmetry-breaking phase transition is governed by the analytically solvable Bernoulli ordinary differential equation (\ref{temporaleq}), whose solution for the spatially homogeneous order parameter $\varphi(t)$ is given by
\begin{eqnarray}\label{sol}
\frac{\varphi (t)}{\varphi (0) }=\frac{ e^{t^2/4\eta\tau_Q}}{\sqrt{1+\varphi (0)^2\sqrt{\frac{\pi \tau_Q}{2\eta}}\mathrm{erfi}(\frac{t}{\sqrt{2\eta \tau_Q}})}}
\end{eqnarray}
where $\varphi (0) =\varphi (t=0)$ and $\mathrm{erfi}(y)=\frac{2}{\sqrt{\pi}}\int_0^y e^{y'^2}dy'$. Thermal noise is neglected in Eq.~(\ref{temporaleq}), with $\varphi(0)$ effectively encoding its influence. The post-transition freeze-out time $+\hat{t}$ marks the end of the impulse regime, when the order parameter recovers  from critical slowing down to resume adiabatic evolution toward the instantaneous broken-symmetry equilibrium. The freeze-out time and the
subsequent amplification dynamics are only logarithmically sensitive (hence, insensitive) to the  precise value of $\varphi(0)$ \cite{suzuki2025deconstructing}. This analytical function describes the time evolution of the order parameter in symmetry-breaking phase transitions within LG theory. 

KZM is traditionally associated with the three stages (adiabatic – impulse -- adiabatic, or {\it AIA}) of the evolution of the order parameter through the phase transition. The freeze-out time $\hat{t}$ defines the boundary between the adiabatic and impulse regimes and can be estimated as the time at which the  relaxation time becomes comparable to the time elapsed from the critical point,
$\left|\epsilon/\dot{\epsilon}\right|$ \cite{kzm6}. Before $-\hat t$ the order parameter, while buffeted by fluctuations, follows adiabatically the minimum of the potential, entering the impulse regime (where potential is too weak to significantly affect its evolution). At $+\hat t$ the symmetry breaking is consummated, as the potential now favors broken symmetry minima, and the order parameter is then forced to choose and adiabatically follow one of them. This is {\it AIA} partitioning of the near-critical evolution.

Attenuation – instantiation -- amplification ({\it aia}) sequence (Fig. \ref{fig1} (a)) resolves the dynamics inside the time interval $[-\hat t, +\hat t]$, and provides justification for the three {\it AIA} stages. It is based on the deconstruction of the time evolution \cite{suzuki2025deconstructing}, best explained using the Langevin equation (Eq. \eqref{langevin}) that illustrates the dynamics of the second-order phase transition via the paradigmatic LG model. Inside that time interval the interplay of the noise and the quadratic part of the LG potential is crucial: At $-\hat t$ the parabola representing it becomes too weak to contain fluctuations induced by noise. Therefore, the order parameter begins to ``random walk’’, slowly departing from the symmetric minimum, while it is nevertheless attenuated, especially in the overdamped case. Thus, $\Phi$ is still somewhat confined by the gradually flattening parabola, although by $t=0$ potential is flat and confinement disappears. The expectation value of $\Phi$ decays -- is {\it attenuated} -- in this interval starting near $-\hat t$, so the fluctuations imprinted by the noise are mostly erased. However, as $t=0$ is approached, the confining parabola disappears. The potential is essentially flat, so that the fluctuations imprinted by the noise result in an unrestrained random walk of the order parameter. Moreover, for $t>0$ they are amplified by evolution in the inverted parabola, and, therefore, the fluctuations introduced near $t=0$ are {\it instantiated}: They seed broken symmetry domains of $\Phi$ as the quadratic potential is now ``upside down’’, resulting in {\it amplification} that favors fluctuations imprinted near $t=0$. As a result, fluctuations introduced in the immediate vicinity of $t=0$ have a dominant influence on the structure of the broken symmetry state (e.g., play a more consequential role in determining the location of topological defects, \cite{suzuki2025machine}) than the fluctuations introduced by noise just before $+\hat t$ (which are not amplified as much). 

The analytical solution in Eq.~(\ref{sol}) provides a direct description of {\it aia} dynamics of fluctuations during
a symmetry-breaking phase transition. To verify this, we consider the evolution of
the order parameter in the three regimes separated by the critical point (Fig. \ref{fig1} (b)).

Before the transition, $t<0$, the quench parameter satisfies $\epsilon(t)<0 $, and the symmetric state $\varphi=0$ is the stable minimum of the
LG potential. Neglecting the nonlinear term, Eq.~(\ref{temporaleq}) becomes $\eta\dot{\varphi}\simeq \frac{\epsilon(t)}{2}\varphi$. Since $\epsilon(t)<0$, fluctuations are suppressed as the system approaches the
critical point, $
\varphi(t)\rightarrow 0$. This corresponds to the attenuation stage: fluctuations present before the
transition are reduced by the restoring force of the symmetric phase.

At the critical point, $t=0$, $\epsilon(0)=0$, the quadratic term in the potential vanishes, and so does the restoring force. The order parameter no longer follows the instantaneous equilibrium
state, and the fluctuations present in the vicinity of the critical point
become imprinted as the seeds of the broken-symmetry state. This corresponds to
the instantiation stage.

After the transition point is traversed ($t>0$), the symmetric state becomes unstable and the
potential develops broken-symmetry minima at $\varphi_{\rm eq}(t)= \sqrt{\epsilon(t)}= \sqrt{\frac{t}{\tau_Q}}$. The fluctuations are subsequently amplified by the unstable dynamics, as
captured by the exponential growth factor in Eq.~(\ref{sol}), $\frac{\varphi (t)}{\varphi (0) } \simeq\exp\left(\frac{t^2}{4\eta\tau_Q}\right)$,
until the order parameter approaches the adiabatically evolving broken-symmetry
minimum. This is the amplification stage.

Thus, Eq.~(\ref{sol}) describes the continuous evolution of the order parameter through    the critical point where the {\it aia} sequence resolves the dynamics underlying the {\it AIA} partitioning of the near-critical interval, accounting for the KZM scaling. In this paper, we show that the order-parameter dynamics during the bend Fr\'{e}edericksz transition \cite{de1993physics} in nematic LCs are remarkably well described by this simple analytical expression, which captures the dynamical picture outlined above.\\

 Here we use the bend Fr\'{e}edericksz transition, in which LC molecules spontaneously change their alignment when an applied electric field exceeds a threshold voltage $V_c$ (Fig. \ref{fig2}). Due to negative dielectric anisotropy, the molecules tilt away from their initial homeotropic alignment. Because the system is rotationally symmetric about the cell normal, different regions can spontaneously choose different in-plane orientations $\psi$, leading to the formation of domains and topological defects such as umbilics \cite{de1993physics}.

Because LCs are birefringent, their molecular alignment can be observed using polarized-light microscopy. Between crossed polarizers, the transmitted intensity is $A=A_0\sin^2(2\psi)\sin^2\left(\frac{\Delta}{2}\right)$, where $\psi$ is the azimuthal angle of the in-plane director
relative to the polarizer axis, and  $\Delta$ is the optical phase retardance. For small director tilts, the optical phase retardance satisfies $\Delta\propto\varphi^2$, where $\varphi$ is the maximum tilt angle at the cell midplane. In the small-retardance limit, this gives $A\propto \varphi^4$ (Experimental details are provided in the Supplemental Material \cite{suppl}).

\begin{figure*}[t]
\centering
{%
\includegraphics[clip,width=2\columnwidth]{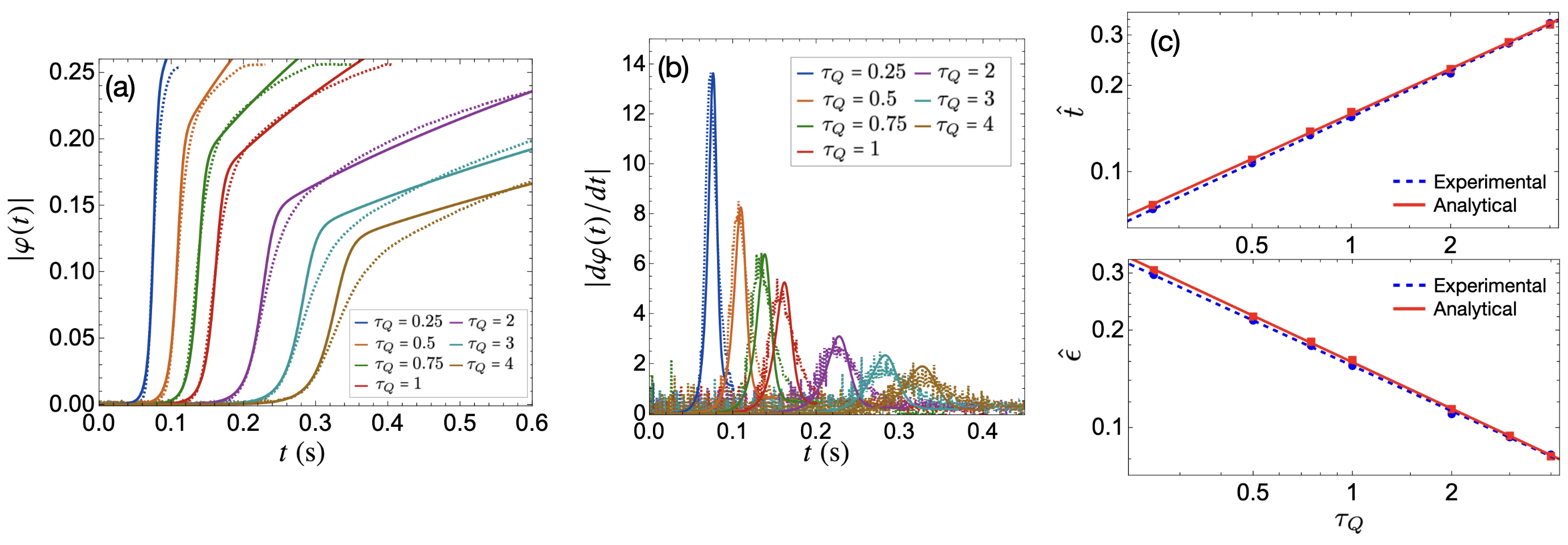} 
}
\caption{(a) Time evolution of the order parameter $|\varphi (t)|$ extracted from experiment (dashed lines), together with the analytical function (solid lines) fitted using Eq. (\ref{sol}). (b) Time evolution of  $|\frac{d}{dt}\varphi (t)|$ extracted from experiment (dashed lines), together with the analytical function (solid lines) fitted using the time derivative of Eq. (\ref{sol}). From left to right, the curves correspond to $\tau_Q = 0.25, 0.5, 0.75, 1, 2, 3,$ and $4$ (s), respectively, with  colors ranging from blue to brown. (c) Scaling of the freeze-out time $\hat{t}$ and $\hat{\epsilon}=\epsilon(\hat{t})$ as functions of the quench timescale $\tau_Q$. The dashed blue line is obtained from the experimental data, while the solid red line is obtained from the analytical function.} 
\label{fig3}
\end{figure*}

Before the transition, the molecules are  perpendicular to the cell plane, and the polarizers are crossed so that almost no light is transmitted. As the molecules tilt away from this initial state, ordinary and extraordinary modes of propagation induce optical phase retardance $\Delta$, allowing part of light to pass through the analyzer. The transmitted intensity therefore provides a direct optical signal of the evolving order parameter. The nematic material MAT-03-382 used in this experiment has been characterized in
previous experiments~\cite{li2014electro}.  The transition is driven by a linearly ramped AC voltage at 5 kHz. The critical voltage is $V_c \simeq 2.16$ V, consistent with both the material parameters and an independent experimental determination \cite{suppl}.

We extract the order-parameter amplitude $\varphi(t)$ from the spatially averaged transmitted intensity $A(t)$ as the applied voltage crosses the Fr\'{e}edericksz threshold. Averaging over many domains suppresses the dependence on the in-plane orientation $\psi$, giving
\begin{equation}
A(t)\propto\sin^2\!\bigl(\varphi^2(t)\bigr), \qquad
\varphi(t)\propto\sqrt{\arcsin\!\bigl(A(t)^{1/2}\bigr)}.
\end{equation}
In the small-tilt limit, $A\propto\varphi^4$, as discussed above.\\

In Fig.~\ref{fig3}, we compare the time evolution of (a) $|\varphi(t)|$ and (b) $\left|\frac{d}{dt}\varphi(t)\right|$  obtained from the experimental data (dashed lines) with the analytical fit based on Eq.~(\ref{sol}) (solid lines). It can be seen that the analytical expression accurately captures both $|\varphi(t)|$ and $\left|\frac{d}{dt}\varphi(t)\right|$ measured in the experiment.  According to {\it AIA} insights into the KZM, the evolution of the order parameter ceases to be adiabatic at $t \approx -\hat{t}$, before the critical point is reached, and enters an impulse regime in which the externally driven change due to the quench outpaces relaxation. During this interval, fluctuations undergo attenuation, instantiation, and amplification ({\it aia}): fluctuations are attenuated before the transition, become instantiated in the nearcritical time interval, and are subsequently amplified, leading to a rapid catch-up of the order parameter toward the broken-symmetry equilibrium values after the transition. The evolution becomes adiabatic again after the freeze-out time $t \approx +\hat{t}$. Fig.~\ref{fig3} illustrates this behavior in the experimental data, which are accurately captured by the analytical fit. The onset of the rapid increase of the order parameter can be identified with the freeze-out time \(+\hat{t}\), where the evolution switches from the slow pre-transition pace to a rapid catch-up toward the broken-symmetry equilibrium value after the transition. Accordingly, the freeze-out time $+\hat{t}$ can be estimated as the time after the phase transition at \(t=0\) when $\left|\frac{d}{dt}\varphi(t)\right|$ reaches its maximum.

Fig.~\ref{fig3} (c) shows the scaling of $\hat{t}$ and $\hat{\epsilon}=\hat{t}/\tau_Q$ obtained by identifying the freeze-out time $\hat{t}$ at which $\left|\frac{d}{dt}\varphi(t)\right|$ reaches its peak. In the Kibble--Zurek framework, the relaxation time depends on $\epsilon$ as $\tau = \tau_0 / |\epsilon|^{z\nu}$, where $\tau_0$ is a characteristic  relaxation timescale and $z$ and $\nu$ are the dynamical and correlation-length critical exponents, respectively. Using $\tau = \epsilon/\dot{\epsilon}$ as a measure of the time elapsed from when the critical point was crossed one obtains
\begin{eqnarray}\label{znu}
\hat{t} \sim (\tau_0 \tau_Q^{z\nu})^{1/(1+z\nu)}, \quad
\hat{\epsilon} \sim \tau_0^{1/(1+z\nu)}\tau_Q^{-1/(1+z\nu)}.
\end{eqnarray}

For mean-field dynamics, $\nu=1/2$ and $z=2$, giving
\begin{eqnarray}
\hat{t}\sim(\tau_0\tau_Q)^{1/2},\quad
\hat{\epsilon}\sim\tau_0^{1/2}\tau_Q^{-1/2}.
\end{eqnarray}

Both quantities in Fig.~\ref{fig3} (c) exhibit the power-law scaling expected from the {\it AIA} scenario underlying the KZM. From the experimental data, we obtain $\hat{t}\propto\tau_Q^{0.535}$ and $\hat{\epsilon}\propto\tau_Q^{-0.465}$, whereas the analytical fit yields $\hat{t}\propto\tau_Q^{0.523}$ and $\hat{\epsilon}\propto\tau_Q^{-0.477}$. These scaling relations are close to the mean-field predictions above, as was observed by \cite{fowler2017kibble}. \\

The LC experiment we have described provides strong support for the universal predictions of the KZM concerning the dynamics of the order parameter governed by {\it AIA} scenario. The theoretically predicted evolution of the order parameter during a quench is confirmed, and the experimental data are well described by the analytical expression (Eq.~(\ref{sol})) for the order-parameter dynamics derived using the LG theory of symmetry-breaking phase transitions. This evolution directly reveals {\it aia} dynamics (responsible for imprinting fluctuations that initiate symmetry breaking) underlying the {\it AIA} scenario. The freeze-out time extracted from the order-parameter evolution is also found to obey the power-law scaling behavior predicted by the KZM.

%What makes this result particularly striking is that 
The prediction relating the freeze-out time to the quench-time scaling variable was originally derived within mean-field theory, yet it successfully describes an LC system. This finding therefore lends  support to the idea of universality in quenched nonequilibrium phase transitions. Experimental tests of the KZM have long focused on verifying the  defect density scaling. By contrast, the present experiment provides a more direct and compelling probe of the central dynamical picture underlying spontaneous symmetry breaking by probing the {\it AIA} scenario itself through the time evolution of the order parameter and revealing the associated {\it aia} dynamics.

\begin{acknowledgements}
The authors thank Bing-Xiang Li for help in cell preparation. O.D.L. research is supported by NSF grant DMR-2341830. F.S. acknowledges support
from the Los Alamos National Laboratory the Center for Nonlinear Studies under project number
20250614CR-NLS.  \end{acknowledgements}

%\begin{appendices}

%\section{Section title of first appendix}\label{secA1}

%%=============================================%%
%% For submissions to Nature Portfolio Journals %%
%% please use the heading ``Extended Data''.   %%
%%=============================================%%

%%=============================================================%%
%% Sample for another appendix section			       %%
%%=============================================================%%

%% \section{Example of another appendix section}\label{secA2}%
%% Appendices may be used for helpful, supporting or essential material that would otherwise 
%% clutter, break up or be distracting to the text. Appendices can consist of sections, figures, 
%% tables and equations etc.

%\end{appendices}

%%===========================================================================================%%
%% If you are submitting to one of the Nature Portfolio journals, using the eJP submission   %%
%% system, please include the references within the manuscript file itself. You may do this  %%
%% by copying the reference list from your .bbl file, paste it into the main manuscript .tex %%
%% file, and delete the associated \verb+\bibliography+ commands.                            %%
%%===========================================================================================%%

\bibliography{biblio}

%merlin.mbs apsrev4-1.bst 2010-07-25 4.21a (PWD, AO, DPC) hacked
%Control: key (0)
%Control: author (8) initials jnrlst
%Control: editor formatted (1) identically to author
%Control: production of article title (-1) disabled
%Control: page (0) single
%Control: year (1) truncated
%Control: production of eprint (0) enabled
\begin{thebibliography}{56}%
\makeatletter
\providecommand \@ifxundefined [1]{%
 \@ifx{#1\undefined}
}%
\providecommand \@ifnum [1]{%
 \ifnum #1\expandafter \@firstoftwo
 \else \expandafter \@secondoftwo
 \fi
}%
\providecommand \@ifx [1]{%
 \ifx #1\expandafter \@firstoftwo
 \else \expandafter \@secondoftwo
 \fi
}%
\providecommand \natexlab [1]{#1}%
\providecommand \enquote  [1]{``#1''}%
\providecommand \bibnamefont  [1]{#1}%
\providecommand \bibfnamefont [1]{#1}%
\providecommand \citenamefont [1]{#1}%
\providecommand \href@noop [0]{\@secondoftwo}%
\providecommand \href [0]{\begingroup \@sanitize@url \@href}%
\providecommand \@href[1]{\@@startlink{#1}\@@href}%
\providecommand \@@href[1]{\endgroup#1\@@endlink}%
\providecommand \@sanitize@url [0]{\catcode `\\12\catcode `\$12\catcode
  `\&12\catcode `\#12\catcode `\^12\catcode `\_12\catcode `\%12\relax}%
\providecommand \@@startlink[1]{}%
\providecommand \@@endlink[0]{}%
\providecommand \url  [0]{\begingroup\@sanitize@url \@url }%
\providecommand \@url [1]{\endgroup\@href {#1}{\urlprefix }}%
\providecommand \urlprefix  [0]{URL }%
\providecommand \Eprint [0]{\href }%
\providecommand \doibase [0]{http://dx.doi.org/}%
\providecommand \selectlanguage [0]{\@gobble}%
\providecommand \bibinfo  [0]{\@secondoftwo}%
\providecommand \bibfield  [0]{\@secondoftwo}%
\providecommand \translation [1]{[#1]}%
\providecommand \BibitemOpen [0]{}%
\providecommand \bibitemStop [0]{}%
\providecommand \bibitemNoStop [0]{.\EOS\space}%
\providecommand \EOS [0]{\spacefactor3000\relax}%
\providecommand \BibitemShut  [1]{\csname bibitem#1\endcsname}%
\let\auto@bib@innerbib\@empty
%</preamble>
\bibitem [{\citenamefont {Kibble}(1976)}]{kzm1}%
  \BibitemOpen
  \bibfield  {author} {\bibinfo {author} {\bibfnamefont {T.~W.}\ \bibnamefont
  {Kibble}},\ }\href@noop {} {\bibfield  {journal} {\bibinfo  {journal}
  {Journal of Physics A: Mathematical and General}\ }\textbf {\bibinfo {volume}
  {9}},\ \bibinfo {pages} {1387} (\bibinfo {year} {1976})}\BibitemShut
  {NoStop}%
\bibitem [{\citenamefont {Kibble}(1980)}]{kzm2}%
  \BibitemOpen
  \bibfield  {author} {\bibinfo {author} {\bibfnamefont {T.~W.}\ \bibnamefont
  {Kibble}},\ }\href@noop {} {\bibfield  {journal} {\bibinfo  {journal}
  {Physics Reports}\ }\textbf {\bibinfo {volume} {67}},\ \bibinfo {pages} {183}
  (\bibinfo {year} {1980})}\BibitemShut {NoStop}%
\bibitem [{\citenamefont {Zurek}(1985)}]{kzm3}%
  \BibitemOpen
  \bibfield  {author} {\bibinfo {author} {\bibfnamefont {W.~H.}\ \bibnamefont
  {Zurek}},\ }\href@noop {} {\bibfield  {journal} {\bibinfo  {journal}
  {Nature}\ }\textbf {\bibinfo {volume} {317}},\ \bibinfo {pages} {505}
  (\bibinfo {year} {1985})}\BibitemShut {NoStop}%
\bibitem [{\citenamefont {Zurek}(1993)}]{kzm4}%
  \BibitemOpen
  \bibfield  {author} {\bibinfo {author} {\bibfnamefont {W.~H.}\ \bibnamefont
  {Zurek}},\ }\href@noop {} {\bibfield  {journal} {\bibinfo  {journal} {Acta
  physica polonica. B}\ }\textbf {\bibinfo {volume} {24}},\ \bibinfo {pages}
  {1301} (\bibinfo {year} {1993})}\BibitemShut {NoStop}%
\bibitem [{\citenamefont {Zurek}(1996)}]{kzm5}%
  \BibitemOpen
  \bibfield  {author} {\bibinfo {author} {\bibfnamefont {W.~H.}\ \bibnamefont
  {Zurek}},\ }\href@noop {} {\bibfield  {journal} {\bibinfo  {journal} {Physics
  Reports}\ }\textbf {\bibinfo {volume} {276}},\ \bibinfo {pages} {177}
  (\bibinfo {year} {1996})}\BibitemShut {NoStop}%
\bibitem [{\citenamefont {Del~Campo}\ and\ \citenamefont {Zurek}(2014)}]{kzm6}%
  \BibitemOpen
  \bibfield  {author} {\bibinfo {author} {\bibfnamefont {A.}~\bibnamefont
  {Del~Campo}}\ and\ \bibinfo {author} {\bibfnamefont {W.~H.}\ \bibnamefont
  {Zurek}},\ }\href@noop {} {\bibfield  {journal} {\bibinfo  {journal}
  {International Journal of Modern Physics A}\ }\textbf {\bibinfo {volume}
  {29}},\ \bibinfo {pages} {1430018} (\bibinfo {year} {2014})}\BibitemShut
  {NoStop}%
\bibitem [{\citenamefont {Damski}(2005)}]{damski2005simplest}%
  \BibitemOpen
  \bibfield  {author} {\bibinfo {author} {\bibfnamefont {B.}~\bibnamefont
  {Damski}},\ }\href@noop {} {\bibfield  {journal} {\bibinfo  {journal}
  {Physical review letters}\ }\textbf {\bibinfo {volume} {95}},\ \bibinfo
  {pages} {035701} (\bibinfo {year} {2005})}\BibitemShut {NoStop}%
\bibitem [{\citenamefont {Zurek}\ \emph {et~al.}(2005)\citenamefont {Zurek},
  \citenamefont {Dorner},\ and\ \citenamefont {Zoller}}]{zoller}%
  \BibitemOpen
  \bibfield  {author} {\bibinfo {author} {\bibfnamefont {W.~H.}\ \bibnamefont
  {Zurek}}, \bibinfo {author} {\bibfnamefont {U.}~\bibnamefont {Dorner}}, \
  and\ \bibinfo {author} {\bibfnamefont {P.}~\bibnamefont {Zoller}},\
  }\href@noop {} {\bibfield  {journal} {\bibinfo  {journal} {Physical review
  letters}\ }\textbf {\bibinfo {volume} {95}},\ \bibinfo {pages} {105701}
  (\bibinfo {year} {2005})}\BibitemShut {NoStop}%
\bibitem [{\citenamefont {Dziarmaga}(2005)}]{dziarmaga}%
  \BibitemOpen
  \bibfield  {author} {\bibinfo {author} {\bibfnamefont {J.}~\bibnamefont
  {Dziarmaga}},\ }\href@noop {} {\bibfield  {journal} {\bibinfo  {journal}
  {Physical review letters}\ }\textbf {\bibinfo {volume} {95}},\ \bibinfo
  {pages} {245701} (\bibinfo {year} {2005})}\BibitemShut {NoStop}%
\bibitem [{\citenamefont {Polkovnikov}(2005)}]{polkovnikov2005universal}%
  \BibitemOpen
  \bibfield  {author} {\bibinfo {author} {\bibfnamefont {A.}~\bibnamefont
  {Polkovnikov}},\ }\href@noop {} {\bibfield  {journal} {\bibinfo  {journal}
  {Physical Review B—Condensed Matter and Materials Physics}\ }\textbf
  {\bibinfo {volume} {72}},\ \bibinfo {pages} {161201} (\bibinfo {year}
  {2005})}\BibitemShut {NoStop}%
\bibitem [{\citenamefont {Ruutu}\ \emph {et~al.}(1996)\citenamefont {Ruutu},
  \citenamefont {Eltsov}, \citenamefont {Gill}, \citenamefont {Kibble},
  \citenamefont {Krusius}, \citenamefont {Makhlin}, \citenamefont {Placais},
  \citenamefont {Volovik},\ and\ \citenamefont {Xu}}]{ruutu1996vortex}%
  \BibitemOpen
  \bibfield  {author} {\bibinfo {author} {\bibfnamefont {V.}~\bibnamefont
  {Ruutu}}, \bibinfo {author} {\bibfnamefont {V.}~\bibnamefont {Eltsov}},
  \bibinfo {author} {\bibfnamefont {A.}~\bibnamefont {Gill}}, \bibinfo {author}
  {\bibfnamefont {T.}~\bibnamefont {Kibble}}, \bibinfo {author} {\bibfnamefont
  {M.}~\bibnamefont {Krusius}}, \bibinfo {author} {\bibfnamefont {Y.~G.}\
  \bibnamefont {Makhlin}}, \bibinfo {author} {\bibfnamefont {B.}~\bibnamefont
  {Placais}}, \bibinfo {author} {\bibfnamefont {G.}~\bibnamefont {Volovik}}, \
  and\ \bibinfo {author} {\bibfnamefont {W.}~\bibnamefont {Xu}},\ }\href@noop
  {} {\bibfield  {journal} {\bibinfo  {journal} {Nature}\ }\textbf {\bibinfo
  {volume} {382}},\ \bibinfo {pages} {334} (\bibinfo {year}
  {1996})}\BibitemShut {NoStop}%
\bibitem [{\citenamefont {Rysti}\ \emph {et~al.}(2021)\citenamefont {Rysti},
  \citenamefont {M{\"a}kinen}, \citenamefont {Autti}, \citenamefont
  {Kamppinen}, \citenamefont {Volovik},\ and\ \citenamefont
  {Eltsov}}]{rysti2021suppressing}%
  \BibitemOpen
  \bibfield  {author} {\bibinfo {author} {\bibfnamefont {J.}~\bibnamefont
  {Rysti}}, \bibinfo {author} {\bibfnamefont {J.}~\bibnamefont {M{\"a}kinen}},
  \bibinfo {author} {\bibfnamefont {S.}~\bibnamefont {Autti}}, \bibinfo
  {author} {\bibfnamefont {T.}~\bibnamefont {Kamppinen}}, \bibinfo {author}
  {\bibfnamefont {G.}~\bibnamefont {Volovik}}, \ and\ \bibinfo {author}
  {\bibfnamefont {V.}~\bibnamefont {Eltsov}},\ }\href@noop {} {\bibfield
  {journal} {\bibinfo  {journal} {Physical review letters}\ }\textbf {\bibinfo
  {volume} {127}},\ \bibinfo {pages} {115702} (\bibinfo {year}
  {2021})}\BibitemShut {NoStop}%
\bibitem [{\citenamefont {Carmi}\ \emph {et~al.}(2000)\citenamefont {Carmi},
  \citenamefont {Polturak},\ and\ \citenamefont {Koren}}]{carmi}%
  \BibitemOpen
  \bibfield  {author} {\bibinfo {author} {\bibfnamefont {R.}~\bibnamefont
  {Carmi}}, \bibinfo {author} {\bibfnamefont {E.}~\bibnamefont {Polturak}}, \
  and\ \bibinfo {author} {\bibfnamefont {G.}~\bibnamefont {Koren}},\
  }\href@noop {} {\bibfield  {journal} {\bibinfo  {journal} {Physical review
  letters}\ }\textbf {\bibinfo {volume} {84}},\ \bibinfo {pages} {4966}
  (\bibinfo {year} {2000})}\BibitemShut {NoStop}%
\bibitem [{\citenamefont {Maniv}\ \emph {et~al.}(2003)\citenamefont {Maniv},
  \citenamefont {Polturak},\ and\ \citenamefont {Koren}}]{exp}%
  \BibitemOpen
  \bibfield  {author} {\bibinfo {author} {\bibfnamefont {A.}~\bibnamefont
  {Maniv}}, \bibinfo {author} {\bibfnamefont {E.}~\bibnamefont {Polturak}}, \
  and\ \bibinfo {author} {\bibfnamefont {G.}~\bibnamefont {Koren}},\
  }\href@noop {} {\bibfield  {journal} {\bibinfo  {journal} {Physical review
  letters}\ }\textbf {\bibinfo {volume} {91}},\ \bibinfo {pages} {197001}
  (\bibinfo {year} {2003})}\BibitemShut {NoStop}%
\bibitem [{\citenamefont {Sonner}\ \emph {et~al.}(2015)\citenamefont {Sonner},
  \citenamefont {Del~Campo},\ and\ \citenamefont {Zurek}}]{adolfo}%
  \BibitemOpen
  \bibfield  {author} {\bibinfo {author} {\bibfnamefont {J.}~\bibnamefont
  {Sonner}}, \bibinfo {author} {\bibfnamefont {A.}~\bibnamefont {Del~Campo}}, \
  and\ \bibinfo {author} {\bibfnamefont {W.~H.}\ \bibnamefont {Zurek}},\
  }\href@noop {} {\bibfield  {journal} {\bibinfo  {journal} {Nature
  communications}\ }\textbf {\bibinfo {volume} {6}},\ \bibinfo {pages} {7406}
  (\bibinfo {year} {2015})}\BibitemShut {NoStop}%
\bibitem [{\citenamefont {Pyka}\ \emph {et~al.}(2013)\citenamefont {Pyka},
  \citenamefont {Keller}, \citenamefont {Partner}, \citenamefont {Nigmatullin},
  \citenamefont {Burgermeister}, \citenamefont {Meier}, \citenamefont
  {Kuhlmann}, \citenamefont {Retzker}, \citenamefont {Plenio}, \citenamefont
  {Zurek} \emph {et~al.}}]{coulomb}%
  \BibitemOpen
  \bibfield  {author} {\bibinfo {author} {\bibfnamefont {K.}~\bibnamefont
  {Pyka}}, \bibinfo {author} {\bibfnamefont {J.}~\bibnamefont {Keller}},
  \bibinfo {author} {\bibfnamefont {H.}~\bibnamefont {Partner}}, \bibinfo
  {author} {\bibfnamefont {R.}~\bibnamefont {Nigmatullin}}, \bibinfo {author}
  {\bibfnamefont {T.}~\bibnamefont {Burgermeister}}, \bibinfo {author}
  {\bibfnamefont {D.}~\bibnamefont {Meier}}, \bibinfo {author} {\bibfnamefont
  {K.}~\bibnamefont {Kuhlmann}}, \bibinfo {author} {\bibfnamefont
  {A.}~\bibnamefont {Retzker}}, \bibinfo {author} {\bibfnamefont {M.~B.}\
  \bibnamefont {Plenio}}, \bibinfo {author} {\bibfnamefont {W.}~\bibnamefont
  {Zurek}},  \emph {et~al.},\ }\href@noop {} {\bibfield  {journal} {\bibinfo
  {journal} {Nature communications}\ }\textbf {\bibinfo {volume} {4}},\
  \bibinfo {pages} {2291} (\bibinfo {year} {2013})}\BibitemShut {NoStop}%
\bibitem [{\citenamefont {Ulm}\ \emph {et~al.}(2013)\citenamefont {Ulm},
  \citenamefont {Ro{\ss}nagel}, \citenamefont {Jacob}, \citenamefont
  {Deg{\"u}nther}, \citenamefont {Dawkins}, \citenamefont {Poschinger},
  \citenamefont {Nigmatullin}, \citenamefont {Retzker}, \citenamefont {Plenio},
  \citenamefont {Schmidt-Kaler} \emph {et~al.}}]{ulm2013observation}%
  \BibitemOpen
  \bibfield  {author} {\bibinfo {author} {\bibfnamefont {S.}~\bibnamefont
  {Ulm}}, \bibinfo {author} {\bibfnamefont {J.}~\bibnamefont {Ro{\ss}nagel}},
  \bibinfo {author} {\bibfnamefont {G.}~\bibnamefont {Jacob}}, \bibinfo
  {author} {\bibfnamefont {C.}~\bibnamefont {Deg{\"u}nther}}, \bibinfo {author}
  {\bibfnamefont {S.}~\bibnamefont {Dawkins}}, \bibinfo {author} {\bibfnamefont
  {U.}~\bibnamefont {Poschinger}}, \bibinfo {author} {\bibfnamefont
  {R.}~\bibnamefont {Nigmatullin}}, \bibinfo {author} {\bibfnamefont
  {A.}~\bibnamefont {Retzker}}, \bibinfo {author} {\bibfnamefont
  {M.}~\bibnamefont {Plenio}}, \bibinfo {author} {\bibfnamefont
  {F.}~\bibnamefont {Schmidt-Kaler}},  \emph {et~al.},\ }\href@noop {}
  {\bibfield  {journal} {\bibinfo  {journal} {Nature communications}\ }\textbf
  {\bibinfo {volume} {4}},\ \bibinfo {pages} {2290} (\bibinfo {year}
  {2013})}\BibitemShut {NoStop}%
\bibitem [{\citenamefont {Gardas}\ \emph {et~al.}(2018)\citenamefont {Gardas},
  \citenamefont {Dziarmaga}, \citenamefont {Zurek},\ and\ \citenamefont
  {Zwolak}}]{gardas}%
  \BibitemOpen
  \bibfield  {author} {\bibinfo {author} {\bibfnamefont {B.}~\bibnamefont
  {Gardas}}, \bibinfo {author} {\bibfnamefont {J.}~\bibnamefont {Dziarmaga}},
  \bibinfo {author} {\bibfnamefont {W.~H.}\ \bibnamefont {Zurek}}, \ and\
  \bibinfo {author} {\bibfnamefont {M.}~\bibnamefont {Zwolak}},\ }\href@noop {}
  {\bibfield  {journal} {\bibinfo  {journal} {Scientific reports}\ }\textbf
  {\bibinfo {volume} {8}},\ \bibinfo {pages} {4539} (\bibinfo {year}
  {2018})}\BibitemShut {NoStop}%
\bibitem [{\citenamefont {Liu}\ \emph {et~al.}(2020)\citenamefont {Liu},
  \citenamefont {Dziarmaga}, \citenamefont {Gou}, \citenamefont {Dalfovo},\
  and\ \citenamefont {Proukakis}}]{liu2020kibble}%
  \BibitemOpen
  \bibfield  {author} {\bibinfo {author} {\bibfnamefont {I.-K.}\ \bibnamefont
  {Liu}}, \bibinfo {author} {\bibfnamefont {J.}~\bibnamefont {Dziarmaga}},
  \bibinfo {author} {\bibfnamefont {S.-C.}\ \bibnamefont {Gou}}, \bibinfo
  {author} {\bibfnamefont {F.}~\bibnamefont {Dalfovo}}, \ and\ \bibinfo
  {author} {\bibfnamefont {N.~P.}\ \bibnamefont {Proukakis}},\ }\href@noop {}
  {\bibfield  {journal} {\bibinfo  {journal} {Physical Review Research}\
  }\textbf {\bibinfo {volume} {2}},\ \bibinfo {pages} {033183} (\bibinfo {year}
  {2020})}\BibitemShut {NoStop}%
\bibitem [{\citenamefont {Dziarmaga}\ and\ \citenamefont
  {Mazur}(2023)}]{jacek}%
  \BibitemOpen
  \bibfield  {author} {\bibinfo {author} {\bibfnamefont {J.}~\bibnamefont
  {Dziarmaga}}\ and\ \bibinfo {author} {\bibfnamefont {J.~M.}\ \bibnamefont
  {Mazur}},\ }\href@noop {} {\bibfield  {journal} {\bibinfo  {journal}
  {Physical Review B}\ }\textbf {\bibinfo {volume} {107}},\ \bibinfo {pages}
  {144510} (\bibinfo {year} {2023})}\BibitemShut {NoStop}%
\bibitem [{\citenamefont {Schmitt}\ \emph {et~al.}(2022)\citenamefont
  {Schmitt}, \citenamefont {Rams}, \citenamefont {Dziarmaga}, \citenamefont
  {Heyl},\ and\ \citenamefont {Zurek}}]{qc4}%
  \BibitemOpen
  \bibfield  {author} {\bibinfo {author} {\bibfnamefont {M.}~\bibnamefont
  {Schmitt}}, \bibinfo {author} {\bibfnamefont {M.~M.}\ \bibnamefont {Rams}},
  \bibinfo {author} {\bibfnamefont {J.}~\bibnamefont {Dziarmaga}}, \bibinfo
  {author} {\bibfnamefont {M.}~\bibnamefont {Heyl}}, \ and\ \bibinfo {author}
  {\bibfnamefont {W.~H.}\ \bibnamefont {Zurek}},\ }\href@noop {} {\bibfield
  {journal} {\bibinfo  {journal} {Science Advances}\ }\textbf {\bibinfo
  {volume} {8}},\ \bibinfo {pages} {eabl6850} (\bibinfo {year}
  {2022})}\BibitemShut {NoStop}%
\bibitem [{\citenamefont {Sinitsyn}\ \emph {et~al.}(2024)\citenamefont
  {Sinitsyn}, \citenamefont {Sadhasivam},\ and\ \citenamefont
  {Suzuki}}]{sinitsyn2024nonadiabatic}%
  \BibitemOpen
  \bibfield  {author} {\bibinfo {author} {\bibfnamefont {N.~A.}\ \bibnamefont
  {Sinitsyn}}, \bibinfo {author} {\bibfnamefont {V.~G.}\ \bibnamefont
  {Sadhasivam}}, \ and\ \bibinfo {author} {\bibfnamefont {F.}~\bibnamefont
  {Suzuki}},\ }\href@noop {} {\bibfield  {journal} {\bibinfo  {journal} {The
  Journal of Chemical Physics}\ }\textbf {\bibinfo {volume} {160}} (\bibinfo
  {year} {2024})}\BibitemShut {NoStop}%
\bibitem [{\citenamefont {Sadhasivam}\ \emph {et~al.}(2024)\citenamefont
  {Sadhasivam}, \citenamefont {Suzuki}, \citenamefont {Yan},\ and\
  \citenamefont {Sinitsyn}}]{sadhasivam2024parametric}%
  \BibitemOpen
  \bibfield  {author} {\bibinfo {author} {\bibfnamefont {V.~G.}\ \bibnamefont
  {Sadhasivam}}, \bibinfo {author} {\bibfnamefont {F.}~\bibnamefont {Suzuki}},
  \bibinfo {author} {\bibfnamefont {B.}~\bibnamefont {Yan}}, \ and\ \bibinfo
  {author} {\bibfnamefont {N.~A.}\ \bibnamefont {Sinitsyn}},\ }\href@noop {}
  {\bibfield  {journal} {\bibinfo  {journal} {Nature Communications}\ }\textbf
  {\bibinfo {volume} {15}},\ \bibinfo {pages} {10246} (\bibinfo {year}
  {2024})}\BibitemShut {NoStop}%
\bibitem [{\citenamefont {Hindmarsh}\ \emph {et~al.}(2024)\citenamefont
  {Hindmarsh}, \citenamefont {Sauls}, \citenamefont {Zhang}, \citenamefont
  {Autti}, \citenamefont {Haley}, \citenamefont {Heikkinen}, \citenamefont
  {Huber}, \citenamefont {Levitin}, \citenamefont {Lopez-Eiguren},
  \citenamefont {Mayer} \emph {et~al.}}]{hindmarsh}%
  \BibitemOpen
  \bibfield  {author} {\bibinfo {author} {\bibfnamefont {M.}~\bibnamefont
  {Hindmarsh}}, \bibinfo {author} {\bibfnamefont {J.~A.}\ \bibnamefont
  {Sauls}}, \bibinfo {author} {\bibfnamefont {K.}~\bibnamefont {Zhang}},
  \bibinfo {author} {\bibfnamefont {S.}~\bibnamefont {Autti}}, \bibinfo
  {author} {\bibfnamefont {R.~P.}\ \bibnamefont {Haley}}, \bibinfo {author}
  {\bibfnamefont {P.~J.}\ \bibnamefont {Heikkinen}}, \bibinfo {author}
  {\bibfnamefont {S.~J.}\ \bibnamefont {Huber}}, \bibinfo {author}
  {\bibfnamefont {L.~V.}\ \bibnamefont {Levitin}}, \bibinfo {author}
  {\bibfnamefont {A.}~\bibnamefont {Lopez-Eiguren}}, \bibinfo {author}
  {\bibfnamefont {A.~J.}\ \bibnamefont {Mayer}},  \emph {et~al.},\ }\href@noop
  {} {\bibfield  {journal} {\bibinfo  {journal} {Journal of Low Temperature
  Physics}\ }\textbf {\bibinfo {volume} {215}},\ \bibinfo {pages} {495}
  (\bibinfo {year} {2024})}\BibitemShut {NoStop}%
\bibitem [{\citenamefont {Bayocboc~Jr}\ \emph {et~al.}(2024)\citenamefont
  {Bayocboc~Jr}, \citenamefont {Dziarmaga},\ and\ \citenamefont
  {Zurek}}]{bayocboc}%
  \BibitemOpen
  \bibfield  {author} {\bibinfo {author} {\bibfnamefont {F.~A.}\ \bibnamefont
  {Bayocboc~Jr}}, \bibinfo {author} {\bibfnamefont {J.}~\bibnamefont
  {Dziarmaga}}, \ and\ \bibinfo {author} {\bibfnamefont {W.~H.}\ \bibnamefont
  {Zurek}},\ }\href@noop {} {\bibfield  {journal} {\bibinfo  {journal}
  {Physical Review B}\ }\textbf {\bibinfo {volume} {109}},\ \bibinfo {pages}
  {064501} (\bibinfo {year} {2024})}\BibitemShut {NoStop}%
\bibitem [{\citenamefont {Moss}(2025)}]{moss2025universal}%
  \BibitemOpen
  \bibfield  {author} {\bibinfo {author} {\bibfnamefont {I.~G.}\ \bibnamefont
  {Moss}},\ }\href@noop {} {\bibfield  {journal} {\bibinfo  {journal} {arXiv
  preprint arXiv:2504.21641}\ } (\bibinfo {year} {2025})}\BibitemShut {NoStop}%
\bibitem [{\citenamefont {Tyagi}\ \emph {et~al.}(2025)\citenamefont {Tyagi},
  \citenamefont {Suzuki}, \citenamefont {Chernyak},\ and\ \citenamefont
  {Sinitsyn}}]{tyagi2025asymmetry}%
  \BibitemOpen
  \bibfield  {author} {\bibinfo {author} {\bibfnamefont {B.}~\bibnamefont
  {Tyagi}}, \bibinfo {author} {\bibfnamefont {F.}~\bibnamefont {Suzuki}},
  \bibinfo {author} {\bibfnamefont {V.~A.}\ \bibnamefont {Chernyak}}, \ and\
  \bibinfo {author} {\bibfnamefont {N.~A.}\ \bibnamefont {Sinitsyn}},\
  }\href@noop {} {\bibfield  {journal} {\bibinfo  {journal} {Physical Review
  A}\ }\textbf {\bibinfo {volume} {111}},\ \bibinfo {pages} {032205} (\bibinfo
  {year} {2025})}\BibitemShut {NoStop}%
\bibitem [{\citenamefont {Suzuki}\ \emph {et~al.}(2026)\citenamefont {Suzuki},
  \citenamefont {Li},\ and\ \citenamefont {Zurek}}]{suzuki2025machine}%
  \BibitemOpen
  \bibfield  {author} {\bibinfo {author} {\bibfnamefont {F.}~\bibnamefont
  {Suzuki}}, \bibinfo {author} {\bibfnamefont {Y.~W.}\ \bibnamefont {Li}}, \
  and\ \bibinfo {author} {\bibfnamefont {W.~H.}\ \bibnamefont {Zurek}},\
  }\href@noop {} {\bibfield  {journal} {\bibinfo  {journal} {Phys. Rev. Lett.}\
  }\textbf {\bibinfo {volume} {137}},\ \bibinfo {pages} {157301} (\bibinfo
  {year} {2026})}\BibitemShut {NoStop}%
\bibitem [{\citenamefont {Grabarits}\ \emph {et~al.}(2026)\citenamefont
  {Grabarits}, \citenamefont {Balducci},\ and\ \citenamefont {del
  Campo}}]{grabarits2026fighting}%
  \BibitemOpen
  \bibfield  {author} {\bibinfo {author} {\bibfnamefont {A.}~\bibnamefont
  {Grabarits}}, \bibinfo {author} {\bibfnamefont {F.}~\bibnamefont {Balducci}},
  \ and\ \bibinfo {author} {\bibfnamefont {A.}~\bibnamefont {del Campo}},\
  }\href@noop {} {\bibfield  {journal} {\bibinfo  {journal} {PRX Quantum}\
  }\textbf {\bibinfo {volume} {7}},\ \bibinfo {pages} {010322} (\bibinfo {year}
  {2026})}\BibitemShut {NoStop}%
\bibitem [{\citenamefont {Suzuki}\ \emph {et~al.}(2025)\citenamefont {Suzuki},
  \citenamefont {Malla},\ and\ \citenamefont {Sinitsyn}}]{suzuki2025competing}%
  \BibitemOpen
  \bibfield  {author} {\bibinfo {author} {\bibfnamefont {F.}~\bibnamefont
  {Suzuki}}, \bibinfo {author} {\bibfnamefont {R.~K.}\ \bibnamefont {Malla}}, \
  and\ \bibinfo {author} {\bibfnamefont {N.~A.}\ \bibnamefont {Sinitsyn}},\
  }\href@noop {} {\bibfield  {journal} {\bibinfo  {journal} {Physical Review
  A}\ }\textbf {\bibinfo {volume} {112}},\ \bibinfo {pages} {013307} (\bibinfo
  {year} {2025})}\BibitemShut {NoStop}%
\bibitem [{\citenamefont {Zhang}\ \emph {et~al.}(2025)\citenamefont {Zhang},
  \citenamefont {Bayocboc~Jr},\ and\ \citenamefont
  {Dziarmaga}}]{zhang2025kibble}%
  \BibitemOpen
  \bibfield  {author} {\bibinfo {author} {\bibfnamefont {Y.}~\bibnamefont
  {Zhang}}, \bibinfo {author} {\bibfnamefont {F.~A.}\ \bibnamefont
  {Bayocboc~Jr}}, \ and\ \bibinfo {author} {\bibfnamefont {J.}~\bibnamefont
  {Dziarmaga}},\ }\href@noop {} {\bibfield  {journal} {\bibinfo  {journal}
  {Physical Review B}\ }\textbf {\bibinfo {volume} {112}},\ \bibinfo {pages}
  {134420} (\bibinfo {year} {2025})}\BibitemShut {NoStop}%
\bibitem [{\citenamefont {Dziarmaga}(2026)}]{dziarmaga2026monte}%
  \BibitemOpen
  \bibfield  {author} {\bibinfo {author} {\bibfnamefont {J.}~\bibnamefont
  {Dziarmaga}},\ }\href@noop {} {\bibfield  {journal} {\bibinfo  {journal}
  {arXiv preprint arXiv:2603.16509}\ } (\bibinfo {year} {2026})}\BibitemShut
  {NoStop}%
\bibitem [{\citenamefont {Sinitsyn}\ and\ \citenamefont
  {Pokrovsky}(2026)}]{sinitsyn2026quasi}%
  \BibitemOpen
  \bibfield  {author} {\bibinfo {author} {\bibfnamefont {N.}~\bibnamefont
  {Sinitsyn}}\ and\ \bibinfo {author} {\bibfnamefont {V.}~\bibnamefont
  {Pokrovsky}},\ }\href@noop {} {\emph {\bibinfo {title} {Quasi-Adiabatic
  Effects: Introduction to Geometric Phases and Landau-Zener Transitions}}},\
  Oxford Graduate Texts\ (\bibinfo  {publisher} {OUP Oxford},\ \bibinfo
  {address} {Oxford},\ \bibinfo {year} {2026})\BibitemShut {NoStop}%
\bibitem [{\citenamefont {Valizadeh}\ \emph {et~al.}(2026)\citenamefont
  {Valizadeh}, \citenamefont {Dillmann},\ and\ \citenamefont
  {Keim}}]{valizadeh2026symmetry}%
  \BibitemOpen
  \bibfield  {author} {\bibinfo {author} {\bibfnamefont {A.}~\bibnamefont
  {Valizadeh}}, \bibinfo {author} {\bibfnamefont {P.}~\bibnamefont {Dillmann}},
  \ and\ \bibinfo {author} {\bibfnamefont {P.}~\bibnamefont {Keim}},\
  }\href@noop {} {\bibfield  {journal} {\bibinfo  {journal} {Physical Review
  Research}\ }\textbf {\bibinfo {volume} {8}},\ \bibinfo {pages} {013146}
  (\bibinfo {year} {2026})}\BibitemShut {NoStop}%
\bibitem [{\citenamefont {Du}\ \emph {et~al.}(2023)\citenamefont {Du},
  \citenamefont {Fang}, \citenamefont {Won}, \citenamefont {De}, \citenamefont
  {Huang}, \citenamefont {Xu}, \citenamefont {You}, \citenamefont
  {G{\'o}mez-Ruiz}, \citenamefont {Del~Campo},\ and\ \citenamefont
  {Cheong}}]{du2023kibble}%
  \BibitemOpen
  \bibfield  {author} {\bibinfo {author} {\bibfnamefont {K.}~\bibnamefont
  {Du}}, \bibinfo {author} {\bibfnamefont {X.}~\bibnamefont {Fang}}, \bibinfo
  {author} {\bibfnamefont {C.}~\bibnamefont {Won}}, \bibinfo {author}
  {\bibfnamefont {C.}~\bibnamefont {De}}, \bibinfo {author} {\bibfnamefont
  {F.-T.}\ \bibnamefont {Huang}}, \bibinfo {author} {\bibfnamefont
  {W.}~\bibnamefont {Xu}}, \bibinfo {author} {\bibfnamefont {H.}~\bibnamefont
  {You}}, \bibinfo {author} {\bibfnamefont {F.~J.}\ \bibnamefont
  {G{\'o}mez-Ruiz}}, \bibinfo {author} {\bibfnamefont {A.}~\bibnamefont
  {Del~Campo}}, \ and\ \bibinfo {author} {\bibfnamefont {S.-W.}\ \bibnamefont
  {Cheong}},\ }\href@noop {} {\bibfield  {journal} {\bibinfo  {journal} {Nature
  Physics}\ }\textbf {\bibinfo {volume} {19}},\ \bibinfo {pages} {1495}
  (\bibinfo {year} {2023})}\BibitemShut {NoStop}%
\bibitem [{\citenamefont {Clark}\ \emph {et~al.}(2016)\citenamefont {Clark},
  \citenamefont {Feng},\ and\ \citenamefont {Chin}}]{clark2016universal}%
  \BibitemOpen
  \bibfield  {author} {\bibinfo {author} {\bibfnamefont {L.~W.}\ \bibnamefont
  {Clark}}, \bibinfo {author} {\bibfnamefont {L.}~\bibnamefont {Feng}}, \ and\
  \bibinfo {author} {\bibfnamefont {C.}~\bibnamefont {Chin}},\ }\href@noop {}
  {\bibfield  {journal} {\bibinfo  {journal} {Science}\ }\textbf {\bibinfo
  {volume} {354}},\ \bibinfo {pages} {606} (\bibinfo {year}
  {2016})}\BibitemShut {NoStop}%
\bibitem [{\citenamefont {Ko}\ \emph {et~al.}(2019)\citenamefont {Ko},
  \citenamefont {Park},\ and\ \citenamefont {Shin}}]{ko2019kibble}%
  \BibitemOpen
  \bibfield  {author} {\bibinfo {author} {\bibfnamefont {B.}~\bibnamefont
  {Ko}}, \bibinfo {author} {\bibfnamefont {J.~W.}\ \bibnamefont {Park}}, \ and\
  \bibinfo {author} {\bibfnamefont {Y.-i.}\ \bibnamefont {Shin}},\ }\href@noop
  {} {\bibfield  {journal} {\bibinfo  {journal} {Nature physics}\ }\textbf
  {\bibinfo {volume} {15}},\ \bibinfo {pages} {1227} (\bibinfo {year}
  {2019})}\BibitemShut {NoStop}%
\bibitem [{\citenamefont {Zhang}\ \emph {et~al.}(2026)\citenamefont {Zhang},
  \citenamefont {Wang}, \citenamefont {Wong}, \citenamefont {Jenkins},
  \citenamefont {Konstantinou}, \citenamefont {Dogra}, \citenamefont
  {Thywissen}, \citenamefont {Eigen},\ and\ \citenamefont
  {Hadzibabic}}]{zhang2026quantum}%
  \BibitemOpen
  \bibfield  {author} {\bibinfo {author} {\bibfnamefont {Y.}~\bibnamefont
  {Zhang}}, \bibinfo {author} {\bibfnamefont {F.}~\bibnamefont {Wang}},
  \bibinfo {author} {\bibfnamefont {P.~H.}\ \bibnamefont {Wong}}, \bibinfo
  {author} {\bibfnamefont {A.~C.}\ \bibnamefont {Jenkins}}, \bibinfo {author}
  {\bibfnamefont {K.}~\bibnamefont {Konstantinou}}, \bibinfo {author}
  {\bibfnamefont {N.}~\bibnamefont {Dogra}}, \bibinfo {author} {\bibfnamefont
  {J.~H.}\ \bibnamefont {Thywissen}}, \bibinfo {author} {\bibfnamefont
  {C.}~\bibnamefont {Eigen}}, \ and\ \bibinfo {author} {\bibfnamefont
  {Z.}~\bibnamefont {Hadzibabic}},\ }\href@noop {} {\bibfield  {journal}
  {\bibinfo  {journal} {arXiv preprint arXiv:2603.08840}\ } (\bibinfo {year}
  {2026})}\BibitemShut {NoStop}%
\bibitem [{\citenamefont {Bowick}\ \emph {et~al.}(1994)\citenamefont {Bowick},
  \citenamefont {Chandar}, \citenamefont {Schiff},\ and\ \citenamefont
  {Srivastava}}]{bowick1994cosmological}%
  \BibitemOpen
  \bibfield  {author} {\bibinfo {author} {\bibfnamefont {M.~J.}\ \bibnamefont
  {Bowick}}, \bibinfo {author} {\bibfnamefont {L.}~\bibnamefont {Chandar}},
  \bibinfo {author} {\bibfnamefont {E.~A.}\ \bibnamefont {Schiff}}, \ and\
  \bibinfo {author} {\bibfnamefont {A.~M.}\ \bibnamefont {Srivastava}},\
  }\href@noop {} {\bibfield  {journal} {\bibinfo  {journal} {Science}\ }\textbf
  {\bibinfo {volume} {263}},\ \bibinfo {pages} {943} (\bibinfo {year}
  {1994})}\BibitemShut {NoStop}%
\bibitem [{\citenamefont {Suzuki}\ and\ \citenamefont
  {Zurek}(2025)}]{suzuki2025deconstructing}%
  \BibitemOpen
  \bibfield  {author} {\bibinfo {author} {\bibfnamefont {F.}~\bibnamefont
  {Suzuki}}\ and\ \bibinfo {author} {\bibfnamefont {W.~H.}\ \bibnamefont
  {Zurek}},\ }\href@noop {} {\bibfield  {journal} {\bibinfo  {journal}
  {Proceedings of the National Academy of Sciences}\ }\textbf {\bibinfo
  {volume} {122}},\ \bibinfo {pages} {e2523903122} (\bibinfo {year}
  {2025})}\BibitemShut {NoStop}%
\bibitem [{\citenamefont {Kleman}\ and\ \citenamefont
  {Lavrentovich}(2006)}]{kleman2006topological}%
  \BibitemOpen
  \bibfield  {author} {\bibinfo {author} {\bibfnamefont {M.}~\bibnamefont
  {Kleman}}\ and\ \bibinfo {author} {\bibfnamefont {O.~D.}\ \bibnamefont
  {Lavrentovich}},\ }\href@noop {} {\bibfield  {journal} {\bibinfo  {journal}
  {Philosophical Magazine}\ }\textbf {\bibinfo {volume} {86}},\ \bibinfo
  {pages} {4117} (\bibinfo {year} {2006})}\BibitemShut {NoStop}%
\bibitem [{\citenamefont {de~Gennes}\ and\ \citenamefont
  {Prost}(1993)}]{de1993physics}%
  \BibitemOpen
  \bibfield  {author} {\bibinfo {author} {\bibfnamefont {P.~G.}\ \bibnamefont
  {de~Gennes}}\ and\ \bibinfo {author} {\bibfnamefont {J.}~\bibnamefont
  {Prost}},\ }\href@noop {} {\emph {\bibinfo {title} {The Physics of Liquid
  Crystals}}},\ \bibinfo {edition} {2nd}\ ed.\ (\bibinfo  {publisher}
  {Clarendon Press},\ \bibinfo {address} {Oxford},\ \bibinfo {year}
  {1993})\BibitemShut {NoStop}%
\bibitem [{\citenamefont {Lavrentovich}(1998)}]{lavrentovich1998topological}%
  \BibitemOpen
  \bibfield  {author} {\bibinfo {author} {\bibfnamefont {O.~D.}\ \bibnamefont
  {Lavrentovich}},\ }\href@noop {} {\bibfield  {journal} {\bibinfo  {journal}
  {Liquid crystals}\ }\textbf {\bibinfo {volume} {24}},\ \bibinfo {pages} {117}
  (\bibinfo {year} {1998})}\BibitemShut {NoStop}%
\bibitem [{\citenamefont {Volovik}\ and\ \citenamefont
  {Lavrentovich}(1983)}]{volovik1983topological}%
  \BibitemOpen
  \bibfield  {author} {\bibinfo {author} {\bibfnamefont {G.~E.}\ \bibnamefont
  {Volovik}}\ and\ \bibinfo {author} {\bibfnamefont {O.~D.}\ \bibnamefont
  {Lavrentovich}},\ }\href@noop {} {\bibfield  {journal} {\bibinfo  {journal}
  {Sov. Phys. JETP}\ }\textbf {\bibinfo {volume} {58}},\ \bibinfo {pages}
  {1159} (\bibinfo {year} {1983})},\ \bibinfo {note} {{\it Zh. Eksp. Teor.
  Fiz.} \textbf{85} (6), 1997--2010 (1983)}\BibitemShut {NoStop}%
\bibitem [{\citenamefont {Klemencic}\ \emph {et~al.}(2026)\citenamefont
  {Klemencic}, \citenamefont {Hoelbl}, \citenamefont {Pal}, \citenamefont
  {Thomas}, \citenamefont {Slavinec},\ and\ \citenamefont
  {Kralj}}]{klemencic2026tuneable}%
  \BibitemOpen
  \bibfield  {author} {\bibinfo {author} {\bibfnamefont {E.}~\bibnamefont
  {Klemencic}}, \bibinfo {author} {\bibfnamefont {A.}~\bibnamefont {Hoelbl}},
  \bibinfo {author} {\bibfnamefont {K.}~\bibnamefont {Pal}}, \bibinfo {author}
  {\bibfnamefont {S.}~\bibnamefont {Thomas}}, \bibinfo {author} {\bibfnamefont
  {M.}~\bibnamefont {Slavinec}}, \ and\ \bibinfo {author} {\bibfnamefont
  {S.}~\bibnamefont {Kralj}},\ }\href@noop {} {\bibfield  {journal} {\bibinfo
  {journal} {Nano-Structures \& Nano-Objects}\ }\textbf {\bibinfo {volume}
  {46}},\ \bibinfo {pages} {101624} (\bibinfo {year} {2026})}\BibitemShut
  {NoStop}%
\bibitem [{\citenamefont {Chuang}\ \emph {et~al.}(1991)\citenamefont {Chuang},
  \citenamefont {Durrer}, \citenamefont {Turok},\ and\ \citenamefont
  {Yurke}}]{chuang1991cosmology}%
  \BibitemOpen
  \bibfield  {author} {\bibinfo {author} {\bibfnamefont {I.}~\bibnamefont
  {Chuang}}, \bibinfo {author} {\bibfnamefont {R.}~\bibnamefont {Durrer}},
  \bibinfo {author} {\bibfnamefont {N.}~\bibnamefont {Turok}}, \ and\ \bibinfo
  {author} {\bibfnamefont {B.}~\bibnamefont {Yurke}},\ }\href@noop {}
  {\bibfield  {journal} {\bibinfo  {journal} {Science}\ }\textbf {\bibinfo
  {volume} {251}},\ \bibinfo {pages} {1336} (\bibinfo {year}
  {1991})}\BibitemShut {NoStop}%
\bibitem [{\citenamefont {Yurke}\ \emph {et~al.}(1992)\citenamefont {Yurke},
  \citenamefont {Pargellis}, \citenamefont {Chuang},\ and\ \citenamefont
  {Turok}}]{yurke1992coarsening}%
  \BibitemOpen
  \bibfield  {author} {\bibinfo {author} {\bibfnamefont {B.}~\bibnamefont
  {Yurke}}, \bibinfo {author} {\bibfnamefont {A.~N.}\ \bibnamefont
  {Pargellis}}, \bibinfo {author} {\bibfnamefont {I.}~\bibnamefont {Chuang}}, \
  and\ \bibinfo {author} {\bibfnamefont {N.}~\bibnamefont {Turok}},\
  }\href@noop {} {\bibfield  {journal} {\bibinfo  {journal} {Physica B:
  Condensed Matter}\ }\textbf {\bibinfo {volume} {178}},\ \bibinfo {pages} {56}
  (\bibinfo {year} {1992})}\BibitemShut {NoStop}%
\bibitem [{not()}]{note:bend}%
  \BibitemOpen
  \href@noop {} {}\bibinfo {note} {Bend Fr\'{e}edericksz transition is a
  realignment of the director away from the homeotropic state in an electric
  field applied parallel to the director of a nematic with a negative
  dielectric anisotropy. Above a field threshold, the director bends, thus the
  name.}\BibitemShut {Stop}%
\bibitem [{\citenamefont {Fowler}\ and\ \citenamefont
  {Dierking}(2017)}]{fowler2017kibble}%
  \BibitemOpen
  \bibfield  {author} {\bibinfo {author} {\bibfnamefont {N.}~\bibnamefont
  {Fowler}}\ and\ \bibinfo {author} {\bibfnamefont {I.}~\bibnamefont
  {Dierking}},\ }\href@noop {} {\bibfield  {journal} {\bibinfo  {journal}
  {ChemPhysChem}\ }\textbf {\bibinfo {volume} {18}},\ \bibinfo {pages} {812}
  (\bibinfo {year} {2017})}\BibitemShut {NoStop}%
\bibitem [{\citenamefont {Laguna}\ and\ \citenamefont {Zurek}(1997)}]{lg}%
  \BibitemOpen
  \bibfield  {author} {\bibinfo {author} {\bibfnamefont {P.}~\bibnamefont
  {Laguna}}\ and\ \bibinfo {author} {\bibfnamefont {W.~H.}\ \bibnamefont
  {Zurek}},\ }\href {\doibase 10.1103/PhysRevLett.78.2519} {\bibfield
  {journal} {\bibinfo  {journal} {Phys. Rev. Lett.}\ }\textbf {\bibinfo
  {volume} {78}},\ \bibinfo {pages} {2519} (\bibinfo {year}
  {1997})}\BibitemShut {NoStop}%
\bibitem [{\citenamefont {Laguna}\ and\ \citenamefont {Zurek}(1998)}]{lg2}%
  \BibitemOpen
  \bibfield  {author} {\bibinfo {author} {\bibfnamefont {P.}~\bibnamefont
  {Laguna}}\ and\ \bibinfo {author} {\bibfnamefont {W.~H.}\ \bibnamefont
  {Zurek}},\ }\href@noop {} {\bibfield  {journal} {\bibinfo  {journal}
  {Physical Review D}\ }\textbf {\bibinfo {volume} {58}},\ \bibinfo {pages}
  {085021} (\bibinfo {year} {1998})}\BibitemShut {NoStop}%
\bibitem [{\citenamefont {Suzuki}\ and\ \citenamefont {Zurek}(2024)}]{fumika}%
  \BibitemOpen
  \bibfield  {author} {\bibinfo {author} {\bibfnamefont {F.}~\bibnamefont
  {Suzuki}}\ and\ \bibinfo {author} {\bibfnamefont {W.~H.}\ \bibnamefont
  {Zurek}},\ }\href@noop {} {\bibfield  {journal} {\bibinfo  {journal}
  {Physical Review Letters}\ }\textbf {\bibinfo {volume} {132}},\ \bibinfo
  {pages} {241601} (\bibinfo {year} {2024})}\BibitemShut {NoStop}%
\bibitem [{\citenamefont {Aguilera}\ \emph {et~al.}(2022)\citenamefont
  {Aguilera}, \citenamefont {Clerc},\ and\ \citenamefont
  {Zambra}}]{aguilera2022vortices}%
  \BibitemOpen
  \bibfield  {author} {\bibinfo {author} {\bibfnamefont {E.}~\bibnamefont
  {Aguilera}}, \bibinfo {author} {\bibfnamefont {M.~G.}\ \bibnamefont {Clerc}},
  \ and\ \bibinfo {author} {\bibfnamefont {V.}~\bibnamefont {Zambra}},\
  }\href@noop {} {\bibfield  {journal} {\bibinfo  {journal} {Nonlinear
  Dynamics}\ }\textbf {\bibinfo {volume} {108}},\ \bibinfo {pages} {3209}
  (\bibinfo {year} {2022})}\BibitemShut {NoStop}%
\bibitem [{\citenamefont {Rottman}\ \emph {et~al.}(2026)\citenamefont
  {Rottman}, \citenamefont {Logari{\'c}}, \citenamefont {Suzuki},\ and\
  \citenamefont {del Campo}}]{rottman2026topological}%
  \BibitemOpen
  \bibfield  {author} {\bibinfo {author} {\bibfnamefont {A.}~\bibnamefont
  {Rottman}}, \bibinfo {author} {\bibfnamefont {L.}~\bibnamefont
  {Logari{\'c}}}, \bibinfo {author} {\bibfnamefont {F.}~\bibnamefont {Suzuki}},
  \ and\ \bibinfo {author} {\bibfnamefont {A.}~\bibnamefont {del Campo}},\
  }\href@noop {} {\bibfield  {journal} {\bibinfo  {journal} {arXiv preprint
  arXiv:2611.02022}\ } (\bibinfo {year} {2026})}\BibitemShut {NoStop}%
\bibitem [{sup()}]{suppl}%
  \BibitemOpen
  \href@noop {} {}\bibinfo {note} {See the Supplemental Material for further
  experimental details.}\BibitemShut {Stop}%
\bibitem [{\citenamefont {Li}\ \emph {et~al.}(2014)\citenamefont {Li},
  \citenamefont {Borshch}, \citenamefont {Shiyanovskii}, \citenamefont {Liu},\
  and\ \citenamefont {Lavrentovich}}]{li2014electro}%
  \BibitemOpen
  \bibfield  {author} {\bibinfo {author} {\bibfnamefont {B.-X.}\ \bibnamefont
  {Li}}, \bibinfo {author} {\bibfnamefont {V.}~\bibnamefont {Borshch}},
  \bibinfo {author} {\bibfnamefont {S.~V.}\ \bibnamefont {Shiyanovskii}},
  \bibinfo {author} {\bibfnamefont {S.-B.}\ \bibnamefont {Liu}}, \ and\
  \bibinfo {author} {\bibfnamefont {O.~D.}\ \bibnamefont {Lavrentovich}},\
  }\href@noop {} {\bibfield  {journal} {\bibinfo  {journal} {Applied Physics
  Letters}\ }\textbf {\bibinfo {volume} {104}} (\bibinfo {year}
  {2014})}\BibitemShut {NoStop}%
\end{thebibliography}%
%% if required, the c\end{document}
%
% ****** End of file apssamp.tex ******

\renewcommand{\theequation}{S\arabic{equation}}
\setcounter{equation}{0}
\section*{Experimental Details}

In the present experiment, the transition is driven by an electric field, which serves as the quench parameter.  The nematic material MAT-03-382~\cite{li2014electro} is confined in a flat sandwich-like cell formed by two optically flat glass plates coated with a transparent conducting indium tin oxide (ITO) electrode. The glass plates are coated with a polyimide SE1211 (Nissan Chemical Industries) that sets homeotropic alignment of the director, i.e., the coating aligns molecules normally to the cell walls. This alignment layer is not rubbed, so the anchoring is azimuthally degenerate in the plane of the cell: there is no preferred in-plane direction imposed on the director.
The material used here has negative dielectric anisotropy, meaning that the molecules  align perpendicularly to the applied electric field. At low field, however, the surface anchoring keeps them in their initial configuration. Once the field reaches a threshold value $V_c$, the molecules tilt away
from the
normal to
the cell. This state is rotationally symmetric, so different regions can choose different in-plane orientations $\psi$, leading to the formation of domains and topological defects such as umbilics \cite{de1993physics}.

Because LCs are birefringent, their molecular alignment can be observed directly with polarized-light microscopy. Between crossed polarizers, the transmitted intensity of a nematic sample is
\begin{eqnarray}
A = A_0 \sin^2(2\psi)\sin^2\!\left(\frac{\Delta}{2}\right),
\end{eqnarray}
where $\psi$ is the azimuthal angle of the in-plane director relative to the polarizer axis, and
\begin{eqnarray}\label{delta}
\Delta = \frac{2\pi}{\lambda}\int_0^{d}\!\left(\frac{n_e n_o}{\sqrt{n_o^2\sin^2\varphi(z)+n_e^2\cos^2\varphi(z)}}-n_o\right)dz
\end{eqnarray}
is the optical phase retardance, with $n_o$ and $n_e$ the ordinary and extraordinary refractive indices, respectively, and $\varphi(z)$ the tilt angle between the local director and the direction of light propagation (normal to the cell). Because the strong surface anchoring pins the director normal to the plates, $\varphi(z)$ vanishes at $z=0,d$ and is largest at the cell midplane; we take $\varphi(z) = \varphi_{\max}\sin(\pi z/d)$, with $\varphi_{\max}$ the maximum (midplane) tilt. For small $\varphi$, the integrand reduces to $\frac{n_o(n_e^2-n_o^2)}{2n_e^2}\varphi^2(z)$, so that
\begin{eqnarray}
\Delta \approx \frac{\pi n_o (n_e^2-n_o^2)\, d}{2\lambda n_e^2}\,\varphi_{\max}^2 ,
\end{eqnarray}
and
\begin{eqnarray}
A \approx A_0\sin^2(2\psi)\sin^2\!\left[\frac{\pi n_o(n_e^2-n_o^2)\,d}{4\lambda n_e^2}\varphi_{\max}^2\right].
\end{eqnarray}
For the weak birefringence $n_e-n_o = 0.08$ of the nematic material MAT-03-382 \cite{li2014electro} and the typical ratio $d/\lambda\sim10$ used here, the prefactor $\pi n_o(n_e^2-n_o^2)d/(4\lambda n_e^2) \approx \pi(n_e-n_o)d/(2\lambda)$ is of order unity, so that $A \propto \varphi_{\max}^4$. In the main text, $\varphi_{\max}$ is identified with the order parameter $\varphi$.

Before the transition, the molecules are  perpendicular to the cell plane, and the polarizers are crossed so that almost no light is transmitted. As the molecules tilt away from this initial state, ordinary and extraordinary modes of propagation induce optical phase retardance $\Delta$, Eq. (\ref{delta}), allowing part of light to pass through the analyzer. The transmitted intensity therefore provides a direct optical signal of the evolving order parameter.

The nematic material MAT-03-382 used in this experiment has been characterized in
previous experiments~\cite{li2014electro}.  The critical voltage $V_c$ for the Fr\'{e}edericksz cell is the voltage where the dielectric torque of orientation overcomes the elastic energy.  This is given by $V_c = \pi \sqrt{K_{33}/\varepsilon_0 \Delta \varepsilon}$, where $\varepsilon_0$ is the vacuum permittivity and $\Delta \varepsilon$ is the dielectric anisotropy (not to be confused with the quench parameter $\epsilon$ defined above).  For MAT-03-382 at the alternating-current frequency 5 kHz, $\Delta \varepsilon = -3.8$ and the bend elastic constant $K_{33} = 15.8 \: \textrm{pN}$ (room-temperature value, at which all experiments were performed), giving a predicted $V_c = 2.16 \: \textrm{V}$.  An AC voltage is applied to the cell at 5 kHz, and the amplitude is ramped linearly.   The $\sqrt{\langle V_c^2 \rangle_t}$ was empirically determined from observing the fluctuations in an ultra-slow ramp, and was found to be in good agreement with this predicted value.

The nematic slab  thickness is approximately 5~$\mu$m, determined by precision glass spacers between the optically flat glass slides.   It is important to note that the critical voltage is independent (to first order) of the cell thickness, thus the $V(t)$ should be uniform over the field of view of the microscope.   There are sparse localized surface imperfections in the LC cell which nucleate defects on every quench, we select a region of the cell for analysis where these are not present.   Testing a sequence of identical quenches shows low or zero correlation in the positions of defects and domains.

\end{document}